%% file: main.tex
\documentclass[sigplan,screen,nonacm]{acmart}
\usepackage{inputenc}
\usepackage{listings}
\usepackage{xcolor}
\usepackage{tikz}
\usetikzlibrary{arrows.meta, positioning, calc, shapes.geometric, fit, backgrounds}
\definecolor{sourceblue}{RGB}{44,95,145}
\definecolor{gapgreen}{RGB}{40,120,95}
\definecolor{machinegray}{RGB}{85,85,85}
\definecolor{lightblue}{RGB}{235,243,250}
\definecolor{lightgreen}{RGB}{232,246,240}
\AtBeginDocument{%
  \providecommand\BibTeX{{%
    \normalfont B\kern-0.5em{\scshape i\kern-0.25em b}\kern-0.8em\TeX}}
  \captionsetup{font={small,sf},labelfont={bf,sf}}
}

\newif\ifremark
\long\def\remark#1{
\ifremark%
        \begingroup%
        \dimen0=\columnwidth
        \advance\dimen0 by -1in%
        \setbox0=\hbox{\parbox[b]{\dimen0}{\protect\em #1}}
        \dimen1=\ht0\advance\dimen1 by 2pt%
        \dimen2=\dp0\advance\dimen2 by 2pt%
        \vskip 0.25pt%
        \hbox to \columnwidth{%
                \vrule height\dimen1 width 3pt depth\dimen2%
                \hss\copy0\hss%
                \vrule height\dimen1 width 3pt depth\dimen2%
        }%
        \endgroup%
\fi}
\remarktrue

\usepackage{fancyvrb}
\usepackage{xcolor}
\usepackage{color}
\usepackage[normalem]{ulem}
\usepackage{graphicx}
\usepackage{booktabs}
\useunder{\uline}{\ul}{}
\definecolor{darkgreen}{RGB}{100,0,100} 

\title{STAPIN and PinSight: Extending Intel Pin with Source-Level Semantics for AI-Assisted Program Analysis}
\author{Harish Patil}
\email{harish.patil@iitbombay.org}
\affiliation{%
 \institution{Independent Researcher}
 \city{Shrewsbury}
 \country{United States}
 }
\author{Idan Shalom}
\email{idan.shalom@intel.com}
\affiliation{%
 \institution{Intel Corporation}
 \country{Israel}
 }
\author{Pablo Sebastian Cabot}
\email{pablo.sebastian.cabot@intel.com}
\affiliation{%
 \institution{Intel Corporation}
 \country{Israel}
 }
\author{Mircea Gherzan}
\email{mircea.gherzan@intel.com}
\affiliation{%
 \institution{Intel Corporation}
 \country{Germany}
 }
\author{Muhammad Mustafa}
\email{muhammad.mustafa@intel.com}
\affiliation{%
 \institution{Intel Corporation}
 \country{Germany}
}

\newcommand{\ignore}[1]{}

\usepackage{eso-pic}
\makeatletter
\renewcommand{\@shortauthors}{}
\makeatother

\begin{document}
\settopmatter{printfolios=true}

\begin{abstract}
\input{sections/0_abstract.tex}
\end{abstract}

\maketitle
\section{Introduction}
\label{sec:intro}
\input{sections/1_introduction.tex}
\section{STAPIN Overview}
\label{sec:stapin-overview}
\input{sections/2_stapin-overview.tex}
\section{Implementation}
\label{sec:implementation}
\input{sections/3_implementation}
\section{Evaluation}
\label{sec:evaluation}
\input{sections/4_evaluation}
\section{PinSight: AI-Assisted Observability on STAPIN}
\label{sec:pinsight}
\input{sections/5_pinsight.tex}
\section{Related Work}
\label{sec:related-work}
\input{sections/6_related_work}
\section{Conclusion}
\label{sec:conclusion}
\input{sections/7_conclusion}
\section{Research Artifact and PinSight Demonstrations}
\label{sec:artifact}
\input{sections/8_appendix}
\bibliographystyle{plain}
\bibliography{references}
\end{document}

%% file: sections/0_abstract.tex
Intel Pin is a widely used dynamic binary instrumentation
(DBI) framework, but its runtime data is not directly
associated with source-level variables, types, or expressions.
STAPIN (Symbol Table API for Pin) integrates debugger-derived
source semantics with Pin's live execution state, providing
Pintools with access to source variables, types, locations,
scopes, and expressions during execution.

Across 22 SPEC CPU2017 benchmark cases, nearly 20,000
first-use symbol queries completed successfully, with
1.21× geometric-mean overhead relative to Pin-only
instrumentation. Query completion does not establish
systematic semantic-value correctness, and the overhead
includes context transfer and instrumentation lifecycle
costs. Optimized-code and multithreaded experiments
demonstrate source-aware analysis and requesting-thread
association across 24,984 recorded checks.

We demonstrate STAPIN through PinSight, an MCP server
that enables LLM clients to construct and execute
task-specific dynamic analyses. Fixed and agent-generated
analyses illustrate selective observation, compiled
aggregation, and a multithreaded cross-routine investigation
with 33.9 million recorded correlation events. These
results demonstrate the feasibility of agent-assisted
source-aware instrumentation; comparisons with GDB are
limited by differing observation policies and timing
boundaries.

%% file: sections/1_introduction.tex
Intel Pin is a widely adopted dynamic binary instrumentation (DBI)
framework for runtime analysis~\cite{LukCMPKLWRH05}. It transparently instruments optimized binaries and provides rich abstractions for observing and instrumenting dynamic program execution, supporting applications from profiling and performance analysis to security and program understanding.

Pin relates dynamic control flow to program structure and source locations, but provides less support for relating runtime data to source-level program objects. A memory profiler may observe an address without knowing which array, structure, or field it belongs to; similarly, compiler developers may need to determine how source variables map to registers or memory during optimized execution. Source-aware Pintools must therefore associate runtime data with variables, types, scopes, and expressions, including in multithreaded applications.

\begin{figure}[t]
\centering

\begin{tikzpicture}[
    font=\small,
    arrow/.style={
        -{Latex[length=2.4mm]},
        line width=0.7pt,
        draw=machinegray
    },
    source/.style={
        draw=sourceblue,
        fill=lightblue,
        line width=0.7pt,
        rounded corners=2pt,
        align=center,
        inner xsep=8pt,
        inner ysep=7pt,
        text width=.84\columnwidth
    },
    gap/.style={
        draw=gapgreen,
        fill=lightgreen,
        densely dashed,
        line width=0.9pt,
        rounded corners=2pt,
        align=center,
        font=\bfseries,
        text=gapgreen,
        minimum width=.55\columnwidth,
        inner ysep=5pt
    },
    machine/.style={
        draw=machinegray,
        line width=0.7pt,
        rounded corners=2pt,
        align=center,
        inner xsep=8pt,
        inner ysep=7pt,
        text width=.78\columnwidth
    }
]

\node[source] (source) {
    {\bfseries\color{sourceblue} Source-Level Data Semantics}
    \\[4pt]
    \begin{tabular}{@{}c@{\qquad}c@{}}
        \textbf{Variables} & \textbf{Expressions} \\[1pt]
        \texttt{balance} &
        \texttt{customer->orders[i].total} \\
        \texttt{items} &
        \texttt{items[0]}
    \end{tabular}
};

\node[
    gap,
    below=8mm of source
] (gap) {
    Semantic Gap
};

\node[
    machine,
    below=8mm of gap
] (machine) {
\textbf{Runtime Data State}\\[2pt]
Registers $\cdot$ Memory Addresses
};

\draw[arrow]
    (machine.north)
    --
    (gap.south);

\draw[arrow]
    (gap.north)
    --
    (source.south);

\end{tikzpicture}
\Description{Diagram illustrating the semantic gap between
    Pin's runtime execution state and source-level program
    information, and how STAPIN bridges that gap.}
\caption{
The data-semantic gap addressed by STAPIN. Pin provides rich instrumentation and control-flow abstractions, but runtime data is not directly associated with source-level variables, types, and expressions. STAPIN bridges this gap using debug information and live program state.
}
\label{fig:semantic-gap}
\end{figure}
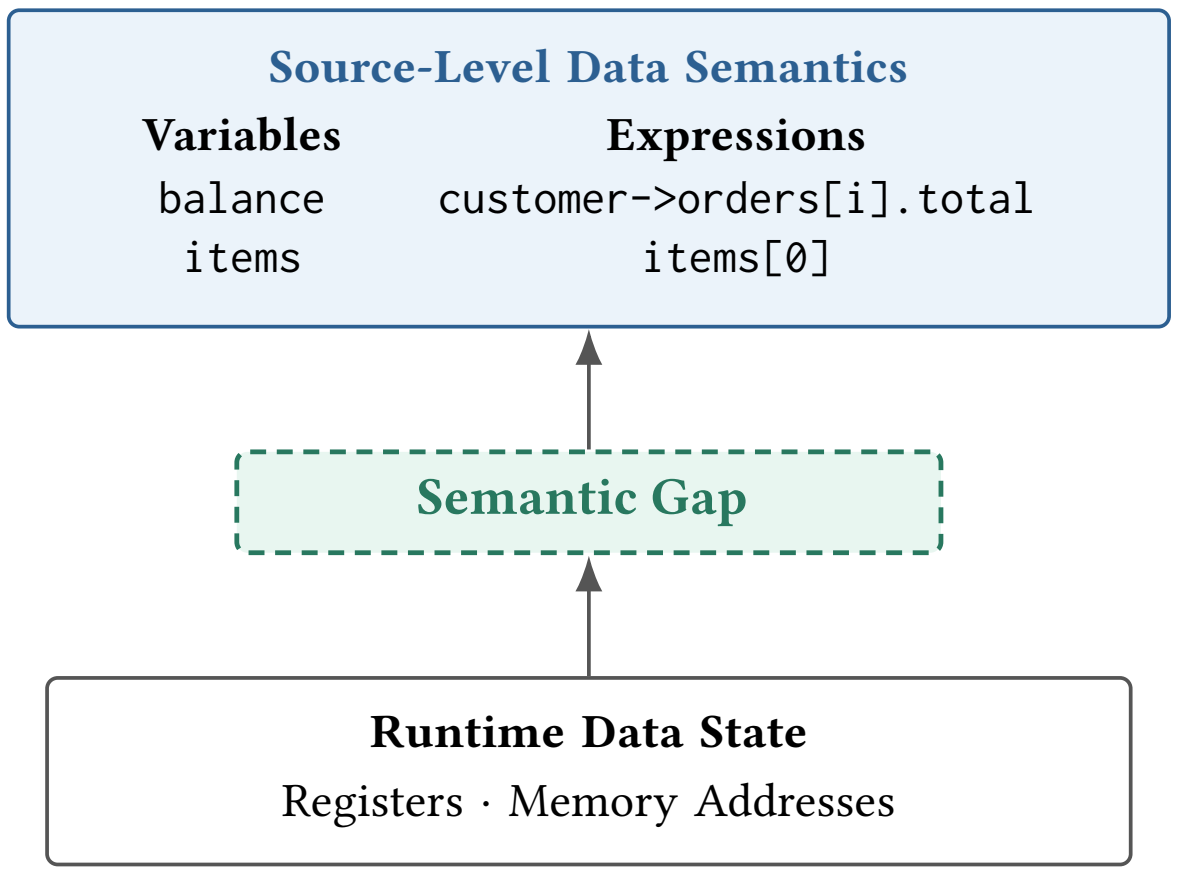
Figure~\ref{fig:semantic-gap} illustrates this data-semantic gap.
Without STAPIN, source-aware Pintools must combine debug
information (e.g., DWARF~\cite{DWARF6} or
PDB~\cite{microsoft_pdb}) with Pin's runtime state to
reconstruct source-level semantics. This is cumbersome
for hand-written Pintools and AI-assisted analysis.

\begin{figure}[t]
\centering

\begin{tikzpicture}[
  font=\footnotesize,
  node distance=6mm,
  inputbox/.style={
    draw,
    rounded corners=3pt,
    line width=0.7pt,
    align=center,
    inner xsep=4pt,
    inner ysep=5pt,
    text width=.38\columnwidth
  },
  mainbox/.style={
    draw,
    rounded corners=3pt,
    line width=0.9pt,
    align=center,
    inner xsep=5pt,
    inner ysep=7pt,
    text width=.78\columnwidth
  },
  answerbox/.style={
    draw,
    rounded corners=3pt,
    line width=0.7pt,
    align=center,
    inner xsep=5pt,
    inner ysep=6pt,
    text width=.78\columnwidth
  },
  appsbox/.style={
    draw,
    rounded corners=3pt,
    line width=0.7pt,
    align=left,
    inner xsep=7pt,
    inner ysep=7pt,
    text width=.78\columnwidth
  },
  sourcecolor/.style={
    fill=blue!5,
    draw=blue!60!black
  },
  machinecolor/.style={
    fill=gray!5,
    draw=gray!70!black
  },
  stapincolor/.style={
    fill=green!10,
    draw=green!60!black
  },
  pinsightcolor/.style={
    fill=orange!10,
    draw=orange!70!black
  },
  flow/.style={
    -{Latex[length=2.3mm]},
    line width=0.9pt,
    draw=gray!70!black
  }
]

\node[inputbox,sourcecolor] (query) {%
  \textbf{Source-Level Expression}\\[2pt]
  \texttt{customer\char`-\char`>balance}%
};

\node[
  inputbox,
  machinecolor,
  right=4mm of query
] (state) {%
  \textbf{Live Execution State}\\[2pt]
  PC • Registers • Memory
};

\node[
  mainbox,
  stapincolor, densely dashed,
  below=8mm of $(query.south)!0.5!(state.south)$
] (stapin) {%
  {\Large\bfseries STAPIN}\\[1pt]
  {\small Source-Level Semantic Runtime API}\\[4pt]
  {\footnotesize
  Variable Resolution \qquad Scope Resolution\\
  Type Resolution \qquad Expression Evaluation}%
};

\node[
  answerbox,
  sourcecolor,
  below=7mm of stapin
] (answer) {%
  \textbf{Source-Level Answer}\\[2pt]
  \texttt{customer\char`-\char`>balance = 1250.00}%
};

\node[
  appsbox,
  below=6mm of answer
] (apps) {%
  \textbf{Representative Applications}\\[4pt]
  $\checkmark$\ Source-object profiling -- arrays, structs, fields\\[2pt]
  $\checkmark$\ Compiler/debug-info analysis -- variables in  registers, memory, or optimized away\\[2pt]
  $\checkmark$\ Programmatic debugging -- developer-written source-aware Pintools\\[2pt]
  \textcolor{orange!70!black}{%
    \bfseries $\checkmark$\ AI-generated analysis with PinSight%
  }%
};

\draw[flow]
  (query.south) |- ([xshift=-10mm]stapin.north);

\draw[flow]
  (state.south) |- ([xshift=10mm]stapin.north);

\draw[flow]
  (stapin.south) -- (answer.north);

\draw[flow,dashed]
  (answer.south) -- (apps.north);
\end{tikzpicture}

\Description{Architecture diagram showing STAPIN bridging
Intel Pin's dynamic instrumentation and execution contexts
with debugger-derived source-level semantics, enabling
Pintools to query variables, types, locations, and
expressions during program execution.}

\caption{%
STAPIN bridges source-level program abstractions and live execution state through a unified source-level semantic runtime API, enabling source-aware dynamic analyses and higher-level systems such as PinSight.
}
\label{fig:stapin-bridge}
\vspace{-12pt}
\end{figure}
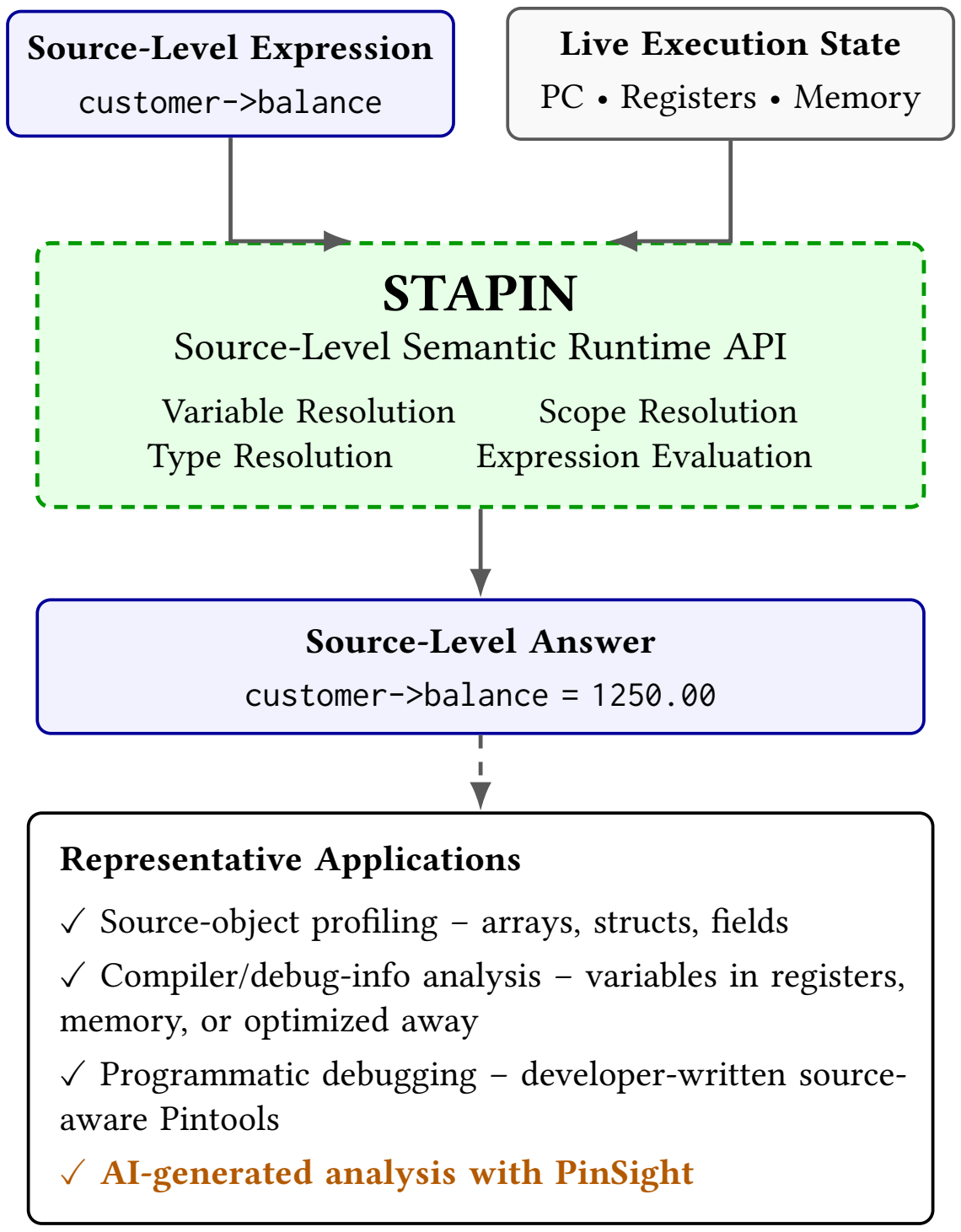
We address this gap with STAPIN, which makes debugger-derived
source semantics a runtime abstraction within Pin's dynamic
instrumentation model: Pin determines where and when instrumentation
executes, while STAPIN provides the source semantics needed to
interpret the execution state observed there.
Figure~\ref{fig:stapin-bridge} shows the role of STAPIN at a conceptual level. A Pintool can pose a source-level query such as “evaluate \texttt{customer->balance}” and use STAPIN’s runtime API to resolve the expression’s variables, types, and scope, and evaluate it against the program’s live execution state.

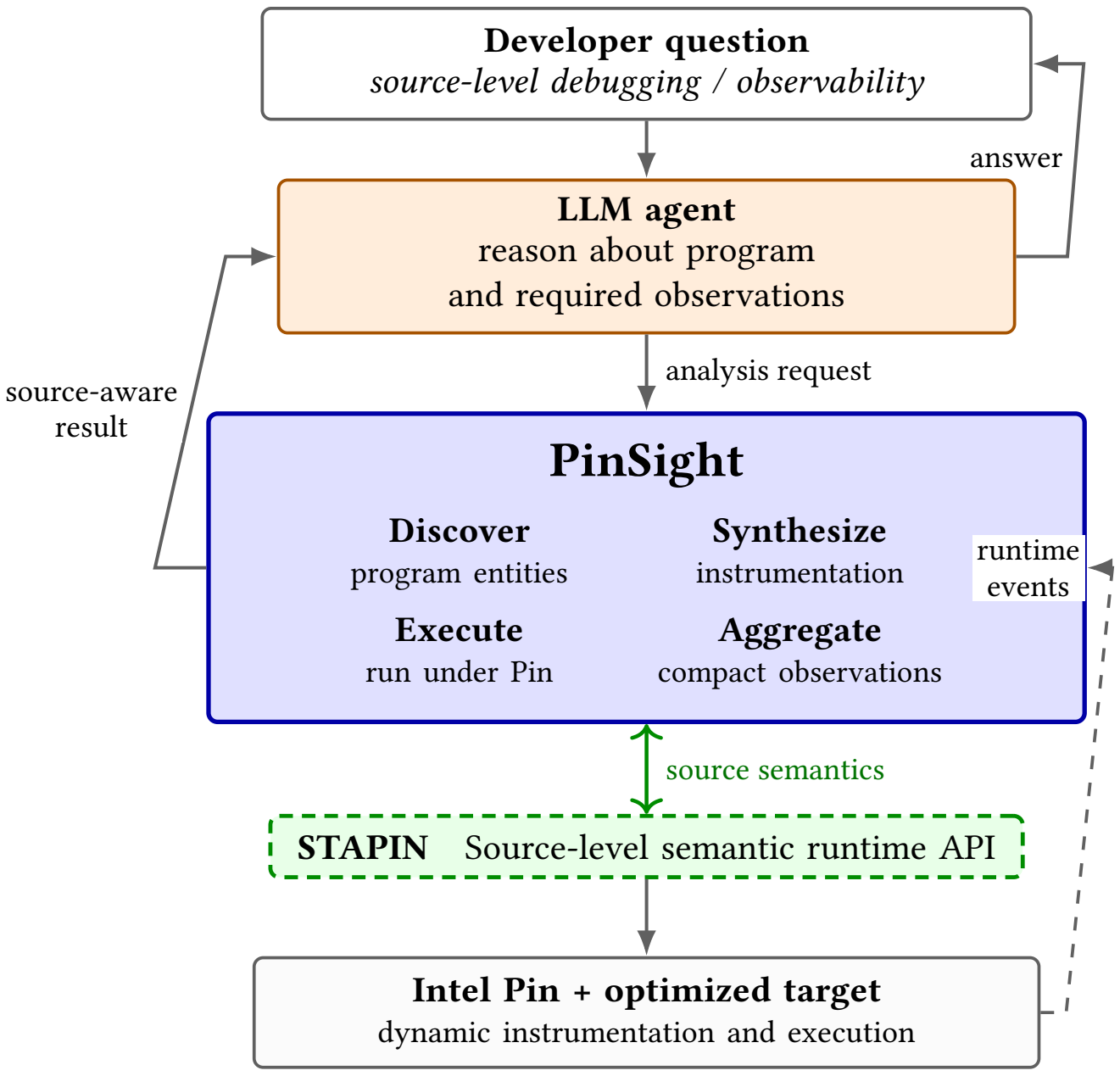
\begin{figure}[t]
\centering
\begin{tikzpicture}[
  font=\footnotesize,
  flow/.style={-{Latex[length=2.0mm]}, line width=0.75pt, draw=gray!75!black},
  dataflow/.style={-{Latex[length=2.0mm]}, line width=0.7pt, draw=gray!75!black, dashed},
  semantic/.style={-{Latex[length=2.0mm]}, line width=0.85pt, draw=green!55!black},
  box/.style={draw=gray!75!black, fill=white, rounded corners=2pt,
              line width=0.7pt, align=center,
              inner xsep=4pt, inner ysep=4pt},
  agent/.style={box, fill=orange!14, draw=orange!65!black,
                text width=2.15in},
  pinsight/.style={box, fill=blue!12, draw=blue!65!black,
                   line width=1.0pt, text width=2.58in,
                   inner ysep=6pt},
  stapin/.style={box, fill=green!9, draw=green!55!black,
                 densely dashed, line width=0.9pt,
                 text width=2.20in, inner ysep=4pt},
  runtime/.style={box, fill=gray!3, text width=2.30in},
  lbl/.style={font=\scriptsize, align=center, fill=white, inner sep=1pt}
]

\node[box, text width=2.25in] (question)
  {\textbf{Developer question}\\[-1pt]
   \emph{source-level debugging / observability}};

\node[agent, below=4.5mm of question] (llm)
  {\textbf{LLM agent}\\[-1pt]
   reason about program\\
   and required observations};

\node[pinsight, below=6mm of llm] (pinsight) {%
  {\large\bfseries PinSight}\\[4pt]
  \begin{tabular}{@{}c@{\hspace{7mm}}c@{}}
    \textbf{Discover} & \textbf{Synthesize}\\[-1pt]
    {\scriptsize program entities} & {\scriptsize instrumentation}\\[3pt]
    \textbf{Execute} & \textbf{Aggregate}\\[-1pt]
    {\scriptsize run under Pin} & {\scriptsize compact observations}
  \end{tabular}
};

\node[stapin, below=7mm of pinsight] (stapin)
  {\textbf{STAPIN}\quad Source-level semantic runtime API};

\node[runtime, below=6mm of stapin] (runtime)
  {\textbf{Intel Pin + optimized target}\\[-1pt]
   \scriptsize dynamic instrumentation and execution};

\draw[flow] (question.south) -- (llm.north);

\draw[flow]
  (llm.south) --
  node[lbl,right=1mm]{analysis request}
  (pinsight.north);

\draw[semantic,<->]
  (pinsight.south) --
  node[lbl,right=1mm,text=green!45!black]{source semantics}
  (stapin.north);

\draw[flow] (stapin.south) -- (runtime.north);

\coordinate (rr) at ($(runtime.east)+(2mm,0)$);
\coordinate (rp) at ($(pinsight.east)+(2mm,0)$);

\draw[dataflow]
  (runtime.east) -- (rr) -- (rp) --
  node[lbl,left=0.5mm,pos=.78]{runtime\\events}
  (pinsight.east);

\coordinate (pl) at ($(pinsight.west)+(-4mm,0)$);
\coordinate (ll) at ($(llm.west)+(-4mm,0)$);

\draw[flow]
  (pinsight.west) -- (pl) --
  node[lbl,left=0.5mm]{source-aware\\result}
  (ll) -- (llm.west);

\coordinate (la) at ($(llm.east)+(4mm,0)$);
\coordinate (qa) at ($(question.east)+(4mm,0)$);

\draw[flow]
  (llm.east) -- (la) --
  node[lbl,left=0.5mm]{answer}
  (qa) -- (question.east);
\end{tikzpicture}
\Description{Workflow diagram illustrating an LLM
agent using PinSight to identify source-level program
entities through STAPIN, generate and execute Pin
instrumentation, and return aggregated runtime
observations.}
\caption{PinSight workflow for AI-assisted debugging
and observability. An LLM agent selects observations
for a source-level question. PinSight uses STAPIN
semantics to discover program entities, synthesize
and execute Pin instrumentation, and aggregate runtime
events into source-aware results.}
\label{fig:pinsight-workflow}
\vspace{-12pt}
\end{figure}

These capabilities allow Pintools to operate on source-level program objects rather than raw machine state, enabling dynamic analyses to be constructed in the same terms in which developers reason about programs.

Software-engineering agents increasingly use source-level
inspection for debugging. Yet interactive debugging may be
inadequate for high-frequency observations or repeated
hypothesis testing. Agents can instead synthesize task-specific
runtime analyses that execute in-process.

PinSight demonstrates this model through an MCP interface
to STAPIN. An LLM agent discovers source-level entities and
constructs a task-specific Pintool that analyzes runtime
events within the target program, returning compact
observations. This lets the agent synthesize instrumentation
and in-process aggregation rather than hand-writing each
analysis. For example, an agent can investigate why a ray
tracer tests rays against bounding boxes that do not overlap
the current ray, without access to the application's source.

The main contributions of this paper are:
\begin{itemize}
\item We present STAPIN, a source-level semantic runtime API for Pin-based dynamic binary instrumentation that integrates debugger-grade source semantics with live instrumentation state.

\item We integrate debugger-grade source semantics into
Pin 4.x, enabling Pintools to resolve source variables
and identify register-resident, memory-resident,
unavailable, and optimized-away locations.

\item We demonstrate STAPIN through PinSight, an MCP server
for constructing task-specific dynamic analyses. Live-agent
experiments show Claude Code generating and executing
task-specific instrumentation, including a multithreaded
analysis. We report the limitations of the GDB comparisons
and distinguish observed task outcomes from systematic
semantic-value validation.

\end{itemize}

%% file: sections/2_stapin-overview.tex
STAPIN extends Pin’s dynamic instrumentation model with source-level runtime semantics. Pintools continue to select instrumentation points using Pin’s images, routines, traces, basic blocks, and instructions, but can use STAPIN when an analysis requires source-level information. STAPIN maps between machine addresses and source locations, exposes source-level symbols together with their types and runtime locations, and evaluates source-level expressions. These services operate either on loaded-image debug information or, for context-sensitive queries, on debug information combined with live program execution state provided by Pin.

This separation is central to STAPIN’s design: Pin determines where and when instrumentation executes, while STAPIN provides the source-level semantics needed to interpret the program state observed there.

\begin{figure}[t]
  \centering
  \resizebox{\columnwidth}{!}{%
  \begin{tikzpicture}[
    font=\small,
    node distance=6mm,
    arrow/.style={
      -{Latex[length=2.4mm]},
      thick
    },
    pinbox/.style={
      draw=blue!60!black,
      fill=blue!5,
      rounded corners=3pt,
      thick,
      align=center,
      minimum width=7.2cm,
      inner sep=5pt
    },
    contextbox/.style={
      draw=blue!60!black,
      fill=blue!5,
      rounded corners=3pt,
      thick,
      align=center,
      minimum width=5.4cm,
      inner sep=5pt
    },
    stapinbox/.style={
      draw=green!60!black,
      fill=green!8,
      rounded corners=4pt,
      densely dashed,
      very thick,
      align=center,
      minimum width=7.2cm,
      inner sep=6pt
    },
    querybox/.style={
      draw=gray!70!black,
      fill=gray!5,
      rounded corners=3pt,
      thick,
      align=center,
      minimum width=2.25cm,
      minimum height=1.45cm,
      inner sep=4pt
    },
    resultbox/.style={
      draw=gray!70!black,
      fill=gray!5,
      rounded corners=3pt,
      thick,
      align=center,
      minimum width=7.2cm,
      inner sep=5pt
    }
  ]

    \node[pinbox] (pintool) {
      \textbf{Pintool}\\[2pt]
      {\footnotesize
      RTN, TRACE, BBL, and INS instrumentation}
    };

    \node[contextbox, below=of pintool] (context) {
      \textbf{Pin Execution Context}\\[2pt]
      {\footnotesize PC, registers, and stack state}
    };

    \node[stapinbox, below=of context] (stapin) {
      {\Large\bfseries STAPIN}\\[1pt]
      {\small Source-Level Runtime API}\\[3pt]
      {\footnotesize \texttt{set\_context(ctx)}}
    };

    \node[pinbox] (pintool) {
      \textbf{Pintool}\\[2pt]
      {\footnotesize
      RTN, TRACE, BBL, and INS instrumentation}
    };

    \node[contextbox, below=of pintool] (context) {
      \textbf{Pin Execution Context}\\[2pt]
      {\footnotesize PC, registers, and stack state}
    };

    \node[stapinbox, below=of context] (stapin) {
      {\Large\bfseries STAPIN}\\[1pt]
      {\small Source-Level Runtime API}\\[4pt]
      {\footnotesize
      Source Locations \qquad Symbols \qquad Expressions}
    };

    \node[resultbox, below=of stapin] (results) {
      \textbf{Source-Level Runtime Information}\\[3pt]
      {\footnotesize
      file and line \quad parameters and locals \quad
      types \quad storage locations \quad values}
    };

    \draw[arrow] (pintool.south) -- (context.north);
    \draw[arrow] (context.south) -- node[right, font=\footnotesize]
      {\texttt{set\_context(ctx)}} (stapin.north);
    \draw[arrow] (stapin.south) -- (results.north);
    \node[pinbox] (pintool) {
      \textbf{Pintool}\\[2pt]
      {\footnotesize
      RTN, TRACE, BBL, and INS instrumentation}
    };

    \node[contextbox, below=of pintool] (context) {
      \textbf{Pin Execution Context}\\[2pt]
      {\footnotesize
      PC, registers, and stack state}
    };

    \node[stapinbox, below=of context] (stapin) {
      {\Large\bfseries STAPIN}\\[1pt]
      {\small Source-Level Runtime API}\\[4pt]
      {\footnotesize
      Source Locations \qquad Symbols \qquad Expressions}
    };

    \node[resultbox, below=of stapin] (results) {
      \textbf{Source-Level Runtime Information}\\[3pt]
      {\footnotesize
      file and line \quad parameters and locals \quad
      types \quad storage locations \quad values}
    };

    \draw[arrow] (pintool.south) -- (context.north);

    \draw[arrow]
      (context.south) --
      node[right, font=\footnotesize] {\texttt{set\_context(ctx)}}
      (stapin.north);

    \draw[arrow] (stapin.south) -- (results.north);
  \end{tikzpicture}
  }%
\Description{STAPIN's context-sensitive query path,
showing how a Pintool supplies Pin execution state
to STAPIN and receives source-level information.}
\caption{STAPIN's context-sensitive runtime query path.
A Pintool supplies Pin's execution context to STAPIN
while retaining Pin's instrumentation abstractions.
STAPIN resolves source-level queries and returns
information for use in the Pintool's analysis.}
  \label{fig:stapin-query-model}
\vspace{-12pt}
\end{figure}
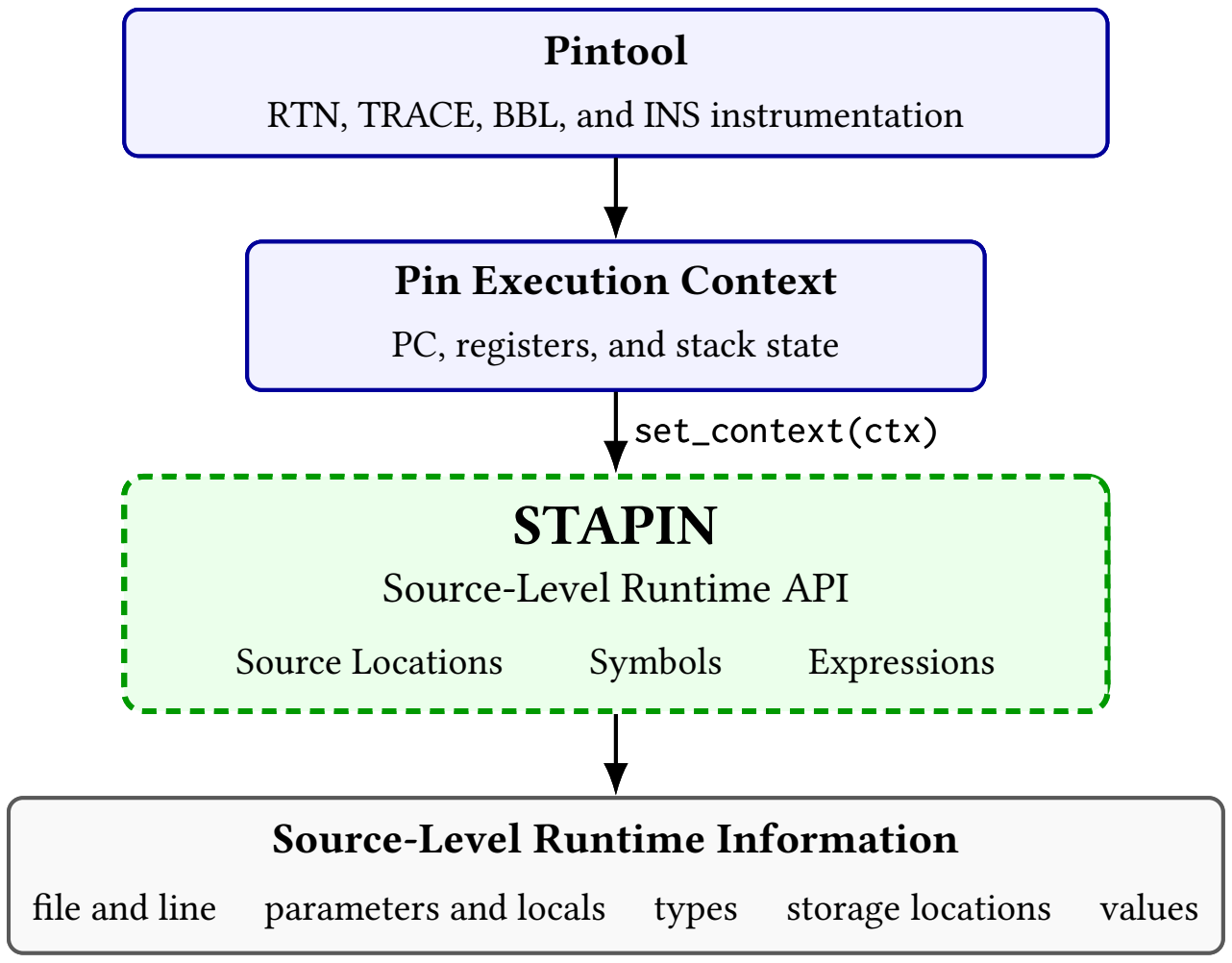
Figure~\ref{fig:stapin-query-model} illustrates how a Pintool
supplies Pin's execution context to STAPIN, enabling source-level
queries against the program's current state.

STAPIN organizes its functionality around three complementary classes of
runtime queries.

\textbf{Source-location queries} map machine addresses to
source files, functions, lines, and columns. Beyond Pin's
basic source-location support, STAPIN handles multiple
source mappings for an executed address, including those
arising from optimization, and resolves source file/line
pairs to runtime addresses. These mappings correlate
dynamic execution with program source.

\textbf{Symbol queries} expose source-level entities,
types, and locations. Context-sensitive queries enumerate
visible symbols or resolve them by name, address, or register.
STAPIN reports types and runtime locations, distinguishing
memory-resident, register-resident, unavailable, and
optimized-away values. A reported location does not
guarantee value recovery. STAPIN also enumerates externally
visible functions and file-scope variables without requiring
a live execution context.

\textbf{Expression queries} evaluate source-level expressions against the live execution state. The current expression evaluator supports C/C++ expressions including variables, structure members, pointer dereferences, and array accesses. These expressions are resolved against the supplied
execution context and return typed runtime values when
the required locations and state are available; otherwise,
evaluation may report an unavailable or unsupported result. 

For example, a Pintool can enumerate routine arguments, inspect their types, and evaluate their runtime values. A debugging-oriented Pintool may similarly evaluate customer->balance without traversing debug metadata or reconstructing variable locations. Pintools can therefore formulate analyses in terms of source-level objects while Pin retains control over where and when instrumentation executes.

%% file: sections/3_implementation.tex
This section describes STAPIN's client/server architecture,
execution-context management, source-level runtime services,
and debug-information integration.
The accompanying research artifact provides precompiled
STAPIN evaluation tools and the server-side plugin,
together with PinSight Core, an independent native-Pin
interactive edition. Section~\ref{sec:artifact} describes
the artifact and its usage.

\subsection{STAPIN Architecture}
\label{sec:stapin-architecture}
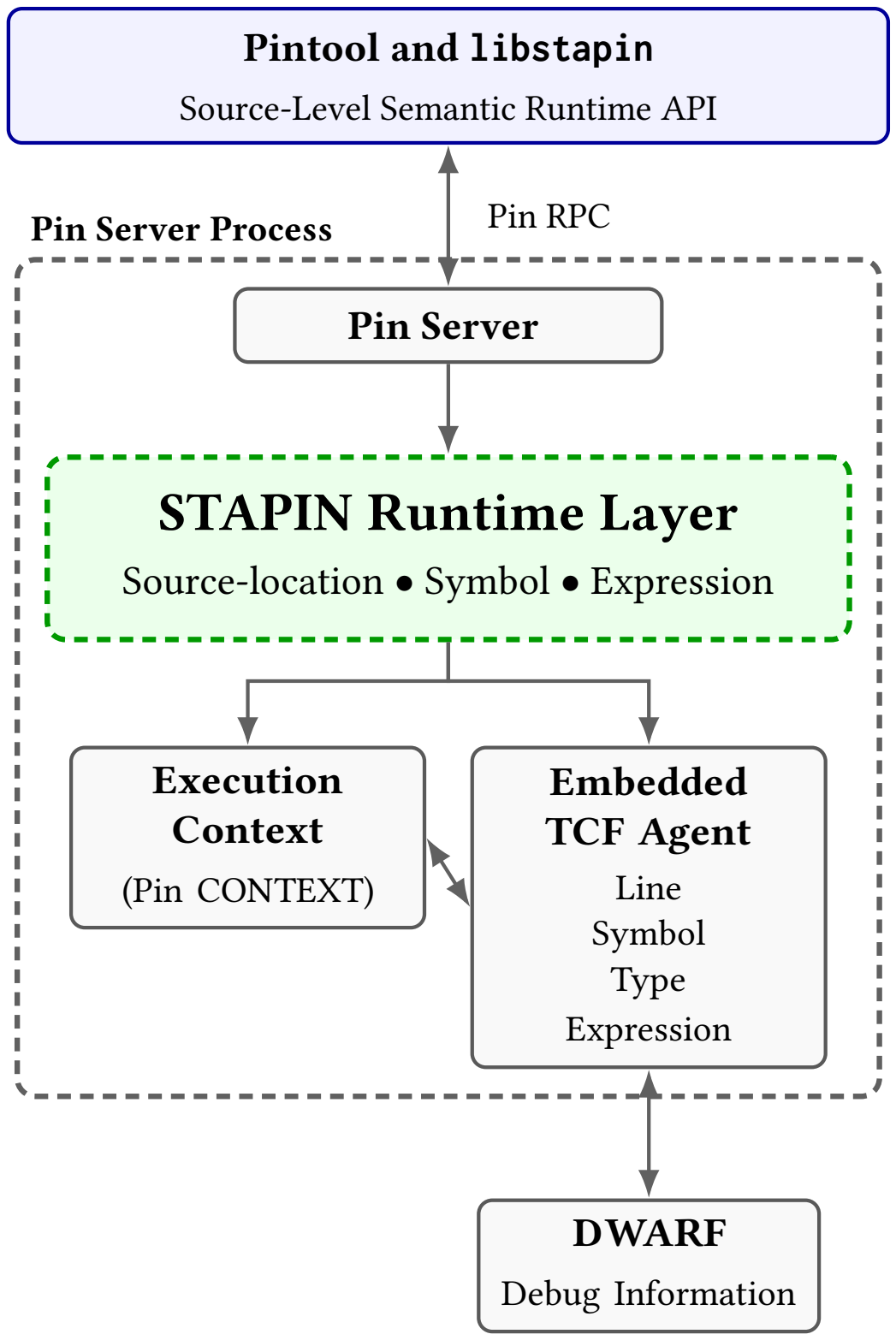
\begin{figure}[t]
  \centering
  \begin{tikzpicture}[
    font=\small,
    arrow/.style={
      -{Latex[length=2.2mm]},
      thick,
      draw=gray!75!black
    },
    bidir/.style={
      {Latex[length=2.2mm]}-{Latex[length=2.2mm]},
      thick,
      draw=gray!75!black
    },
    clientbox/.style={
      draw=blue!60!black,
      fill=blue!5,
      rounded corners=3pt,
      thick,
      align=center,
      minimum width=6.8cm,
      inner sep=5pt
    },
    pinbox/.style={
      draw=gray!70!black,
      fill=gray!5,
      rounded corners=3pt,
      thick,
      align=center,
      minimum width=3.3cm,
      inner sep=5pt
    },
    stapinbox/.style={
      draw=green!60!black,
      fill=green!8,
      rounded corners=4pt,
      densely dashed,
      very thick,
      align=center,
      minimum width=6.2cm,
      inner sep=6pt
    },
    backendbox/.style={
      draw=gray!70!black,
      fill=gray!5,
      rounded corners=3pt,
      thick,
      align=center,
      minimum width=2.8cm,
      minimum height=1.05cm,
      inner sep=4pt
    },
    debuginfo/.style={
      draw=gray!70!black,
      fill=gray!5,
      cylinder,
      shape border rotate=90,
      aspect=0.28,
      thick,
      align=center,
      minimum width=2.5cm,
      minimum height=1.15cm,
      inner sep=3pt
    },
    processbox/.style={
      draw=gray!75!black,
      densely dashed,
      very thick,
      rounded corners=4pt,
      inner sep=6pt
    }
  ]

    \node[clientbox] (client) {
      \textbf{Pintool and \texttt{libstapin}}\\[2pt]
      {\footnotesize Source-Level Semantic Runtime API}
    };

    \node[
      pinbox,
      below=11mm of client
    ] (pinserver) {
      \textbf{Pin Server}
    };

\node[
  stapinbox,
  inner ysep=8pt,
  below=7mm of pinserver
] (plugin) {
  {\Large\bfseries STAPIN Runtime Layer}\\[3pt]
{\small Source-location $\bullet$ Symbol $\bullet$ Expression}
};
    \node[
      draw=gray!70!black,
      fill=gray!5,
      rounded corners=3pt,
      thick,
      align=center,
      text width=2.45cm,
      inner sep=4pt,
      anchor=north,
      xshift=-1.55cm,
      yshift=-8mm
    ] (context) at (plugin.south) {
      \textbf{Execution Context}\\[2pt]
      {\footnotesize (Pin CONTEXT)}
    };

    \node[
      draw=gray!70!black,
      fill=gray!5,
      rounded corners=3pt,
      thick,
      align=center,
      text width=2.45cm,
      inner sep=4pt,
      anchor=north,
      xshift=1.55cm,
      yshift=-8mm
    ] (tcf) at (plugin.south) {
      \textbf{Embedded TCF Agent}\\[2pt]
      {\footnotesize Line \\
        Symbol \\
         Type \\
         Expression}
    };
    \node[
      draw=gray!70!black,
      fill=gray!5,
      rounded corners=3pt,
      thick,
      align=center,
      text width=2.35cm,
      inner sep=4pt,
      anchor=north,
      yshift=-10mm
    ] (dwarf) at (tcf.south) {
      \textbf{DWARF}\\[2pt]
      {\footnotesize Debug Information}
    };
    
    \node[
      processbox,
      fit=(pinserver)(plugin)(context)(tcf),
      label={
        [anchor=south west, font=\footnotesize\bfseries]
        north west:Pin Server Process
      }
    ] (serverprocess) {};

\draw[bidir]
  (client.south) --
  node[
      right,
      xshift=5pt,
      font=\footnotesize
  ] {Pin RPC}
  (pinserver.north);
  
    \draw[arrow] (pinserver.south) -- (plugin.north);
    \draw[arrow] (plugin.south) -- ++(0,-3mm) -| (context.north);
    \draw[arrow] (plugin.south) -- ++(0,-3mm) -| (tcf.north);

    \draw[bidir] (context.east) -- (tcf.west);
    \draw[bidir] (tcf.south) -- (dwarf.north);

  \end{tikzpicture}
\Description{STAPIN implementation architecture showing
a Pintool connected through libstapin and Pin RPC to
a server-side STAPIN runtime. The runtime combines
Pin execution contexts with an embedded TCF agent
that interprets DWARF debug information to provide
source-location, symbol, type, and expression services.}
\caption{STAPIN architecture. A Pintool accesses source-level
semantics through \texttt{libstapin}, which communicates with
a server-side plugin in Pin's server process. The plugin
combines Pin execution contexts with DWARF information
through an embedded Target Communication Framework
(TCF)~\cite{TCF_WindRiver} agent.}
  \label{fig:stapin-architecture}
\vspace{-12pt} 
\end{figure}
Figure~\ref{fig:stapin-architecture} shows STAPIN's architecture:
a lightweight Pintool-facing \texttt{libstapin} library and
a server-side STAPIN plugin hosted by Pin's server (\texttt{pind}).
The \texttt{pind} server is included in the public Linux
distribution of Pin 4.x; our evaluation uses Pin 4.0
(build 99633) on x86-64 Linux.
A Pintool links with \texttt{libstapin}, which communicates via Pin's RPC infrastructure with the server-side STAPIN plugin.
The STAPIN plugin maintains the STAPIN context
needed to associate source-level queries with the execution state
supplied by Pin and delegates debug-information operations to an embedded
TCF agent.
The TCF agent processes the binary's DWARF information and supplies
the symbol, type, line, and expression facilities used by STAPIN's
runtime services.
STAPIN's contribution is the integration of these
existing debugger services with Pin's execution contexts
and instrumentation callbacks, rather than a new
debug-information interpretation engine.
The implementation supports C, C++, and Fortran applications
with supported debug information on Pin 4.x for Linux.
\subsection{Client Runtime and Execution Context}
\label{sec:client-runtime}
A central integration challenge is reconciling Pin’s instrumentation model with the execution context required to interpret source-level debug information. \texttt{libstapin} provides this bridge. In addition to exposing the source-level runtime API, it connects Pin’s view of program execution to the server-side STAPIN runtime. A Pintool initializes \texttt{libstapin} after initializing Pin and selectively registers the images and application threads that it wishes to inspect.

STAPIN makes execution-state transfer explicit and
query-dependent. An analysis routine calls
\texttt{set\_context()} with the current Pin CONTEXT,
associating subsequent symbol and expression queries
with the requesting thread and its execution state.
Register values are obtained from the supplied context;
memory is read from the live application address space.
STAPIN does not provide a coherent cross-thread memory
snapshot. Pin supports full, reduced, and instruction-pointer-only
contexts. All context-dependent queries in our evaluation
used full contexts. Reduced updates transfer only selected
execution state and may retain stale register values for
omitted registers; they should not be used when fresh values
of those registers are required.

Not all STAPIN queries require an execution context.
Runtime-value queries depend on current execution state,
whereas metadata queries, such as
\texttt{get\_symbols\_for\_image()}, can enumerate
externally visible functions and file-scope variables
without one. This separation supports image-level
inspection and execution-context-dependent queries
without requiring every source-level operation to carry
a full context.
\subsection{Source-Level Runtime Services}
\label{sec:runtime-services}

The server-side STAPIN runtime implements the source-level query
classes introduced in Section~\ref{sec:stapin-overview} by combining debug metadata with the
program state maintained as described in Section~\ref{sec:client-runtime}.
The services share the same underlying symbol, type, line, register, and
memory information, but differ in how much live execution state they
require.

\paragraph{Source locations.}
Pin maps an address to a single source location.
STAPIN extends this with \texttt{get\_source\_locations()}
and \texttt{resolve\_source\_line()}, supporting mappings
in both directions. The former maps an address range to
associated source locations; the latter maps a source file,
line, and optional column to runtime addresses.
Optimized code may associate an instruction with multiple
source locations or a source line with multiple machine addresses.

\paragraph{Symbols and types.}
Most symbol queries use the current execution context.
STAPIN uses debug information to identify visible source-level
symbols and recover their types and runtime locations.
Variables may be memory-resident, register-resident,
optimized away, or unavailable when no location can be
recovered. STAPIN exposes these distinctions without requiring
Pintools to interpret debug-location descriptions.
Symbols can be resolved by name, address, register, or
identifier; compound types can be traversed through their
members. Separately, \texttt{get\_symbols\_for\_image()}
enumerates externally visible functions and file-scope
variables without a live execution context.

\paragraph{Expressions.}
Expression evaluation combines symbol and type services
with live execution state. A Pintool passes a source-level
expression to \texttt{evaluate\_expression()}; the server
resolves its symbols and types using debug information
and obtains runtime values from the supplied context.
On success, the value and type are returned to the Pintool;
aggregate results may expose nested fields.
Evaluation may fail if required values are unavailable or
an expression is unsupported. Supported C/C++ expressions
include variable references, pointer dereferences, member
accesses, and array indexing.
\subsection{Debug-Information Backend}
\label{sec:debug-backend}
The STAPIN server plugin embeds an Eclipse Target Communication
Framework (TCF) agent, which provides symbol and type resolution,
source mapping, and expression evaluation~\cite{TCF_WindRiver}.
Rather than reimplementing these services, STAPIN adapts Pin's
execution model to TCF by representing application threads,
supplying register and memory state, tracking relocated images,
and translating runtime addresses for debug-information lookup.
TCF interprets debugging metadata, while STAPIN connects these
semantics to Pin's execution contexts and instrumentation callbacks.

At initialization, the server plugin starts the embedded TCF
framework and runs its event loop on a separate thread. STAPIN
creates a TCF execution context for the instrumented application
and supplies the operations required by the debug-information
services. The adapter exposes application registers and memory,
while per-thread state is updated from contexts supplied by
\texttt{libstapin}. TCF can thus evaluate debug-location
descriptions against the corresponding application's live
execution state.

STAPIN maintains a memory map of images registered by the
Pintool. Each mapped section records its runtime address range
and corresponding object file, enabling translation between
relocated runtime addresses and debug-information addresses.
Image-load and image-unload notifications keep this mapping
synchronized with the application's address space.

Pin RPC separates the Pintool-facing library from server-side
debug-information processing. Requests carry execution state
and query parameters; source locations, symbols, and expression
results return to \texttt{libstapin}. STAPIN deduplicates
recurring variable-length strings, including symbol names,
source-file names, and debug-information identifiers, and
represents them compactly across the RPC interface. This
reduces redundant storage and transfer while keeping the
client representation independent of TCF.

%% file: sections/4_evaluation.tex
STAPIN adds source-level semantics to Pin's dynamic
instrumentation interface. We evaluate its source-query
coverage and incremental overhead, client-observed query
latency, optimized-code variable locations, and requesting-thread
association. These experiments characterize practical costs
and supported behavior rather than establishing comprehensive
semantic correctness.

We use four complementary experiments: STAPINPerf
measures first-use source-query coverage and overhead across
22 SPEC CPU2017 benchmark cases; a phase-timing study
attributes client-observed \texttt{get\_symbols()} latency;
optimized-code experiments examine variable-location
classifications; and a multithreaded SPEC CPU2017 Speed
experiment measures requesting-thread association and
incremental overhead.
\subsection{Experimental Setup and STAPINPerf}
\label{sec:eval-setup}
To measure STAPIN overhead independently of a specific
client analysis, we developed STAPINPerf, a Pintool that
exercises STAPIN's source-semantic query path. Querying
every instruction or routine invocation would make overhead
depend on client-selected query frequency. Instead,
STAPINPerf performs one source-semantic query on the first
dynamic execution of each source-mapped routine, providing
broad execution-driven coverage with bounded query frequency.

STAPINPerf uses Pin's source-location interface to identify
eligible routines in the main executable. Eligibility requires
a nonzero source line and source file at routine entry;
routines lacking either are excluded. Routines are identified
by entry address rather than name, so distinct routines
sharing a name are processed independently. On first execution,
STAPINPerf obtains the Pin context, calls
\texttt{get\_symbols()}, and traverses the returned iterator.
Each query exercises STAPIN's path from live execution state
to source-level symbol information.

To restrict this work to first use, STAPINPerf exploits Pin's JIT
instrumentation lifecycle. An analysis callback is inserted at the
entry of each eligible, unprocessed routine. Its first execution
performs the STAPIN query, marks the routine as processed, and requests
removal of its entry instrumentation. When Pin subsequently regenerates
the entry trace, STAPINPerf suppresses reinsertion of the callback.
Thus, subsequent invocations contain no STAPINPerf analysis call, and
the measured cost does not include persistent routine-entry
instrumentation.

STAPINPerf records lifecycle counters for source-mapped eligibility,
first-use queries and failures, instrumentation removal, and suppressed
reinstrumentation. We use these counters to verify coverage and that
each dynamically reached eligible routine receives at most one STAPIN
first-use operation.

\subsection{Coverage and Whole-Program Overhead}
\label{sec:eval-overhead}

We evaluate whole-program behavior using 22
integer and floating-point SPEC CPU2017
benchmark cases with Rate train inputs.
The campaign comprises 22 named benchmark cases;
the case labeled \texttt{xz\_r} used the
\texttt{657.xz\_s} executable with the Rate
\texttt{train} input rather than the Rate
executable. 
The Rate and Speed timing campaigns ran natively
on a single-socket Intel Core i7-12700H system
exposing 14 cores and one hardware thread per core,
using Pin 4.0 (build 99633). Rate benchmarks ran
sequentially, pinned to CPU 2; the Speed experiments
used CPU sets 2, 2--5, and 2--9 for 1, 4, and 8
threads, respectively.
The \texttt{510.parest\_r} benchmark was
excluded after a GCC 13.3 compilation failure
in bundled deal.II code, before STAPIN
execution. A subsequent GCC 11.5 build with
\texttt{-std=c++03} succeeded without source
changes, but no STAPIN evaluation followed.
For each benchmark, we run native, Pin-only, and STAPINPerf
configurations, with one warmup followed by five measured repetitions.
Pin-only executes under Pin’s JIT without Pintool instrumentation, providing a baseline for measuring STAPINPerf’s incremental end-to-end overhead.
We report ratios computed from the mean of
the five measured repetitions.
Sample coefficients of variation were below 2\%
in 65 of 66 benchmark/configuration combinations;
the exception was Pin-only \texttt{cam4\_r}
at 5.85\%. Ratios use arithmetic mean elapsed
times, and the suite result is their geometric
mean across the 22 cases. SPEC binaries were built separately under
WSL2 using GCC 13.3.0 with \texttt{-g -O2}
and benchmark-specific portability flags.

Before considering performance, we verify that STAPINPerf exercises the
intended semantic-query and instrumentation lifecycle. Across the 22
benchmarks, 95,690 routines have source mappings at their entry and are
therefore eligible for STAPINPerf. The SPEC workloads dynamically reach
19,686 of these routines; STAPINPerf successfully completes its first-use semantic query for all 19,686, with zero failures. 
These counters establish successful query completion and
iterator traversal, not independent correctness of the
returned source-level values.
 For every benchmark, the number of first-use operations, successful queries, and instrumentation-removal requests are identical, with zero query failures. Moreover,
every benchmark exercises the reinstrumentation path, for which
STAPINPerf correctly suppresses callbacks for already processed
routines. Thus, the performance measurements below cover nearly 20,000
successful first-use symbol queries while satisfying the lifecycle invariants described in Section~\ref{sec:eval-setup}.

\begin{figure}[t]
  \centering
  \includegraphics[width=\columnwidth]{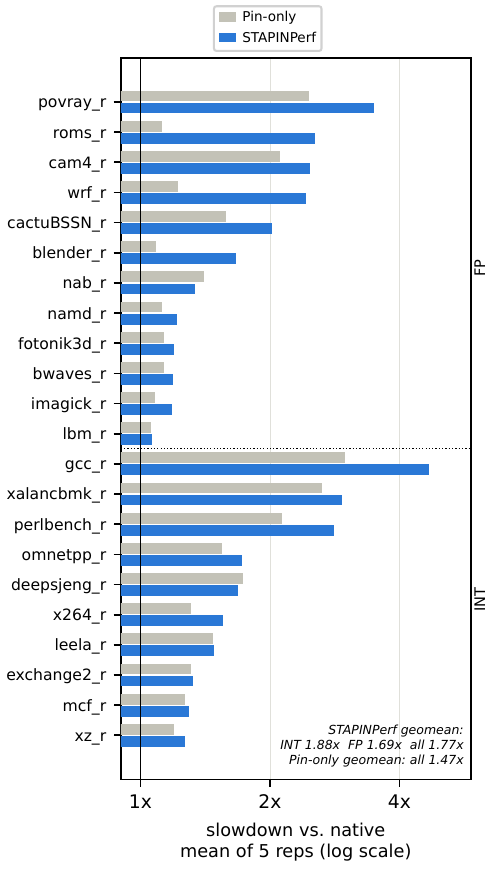}
  \caption{Whole-program overhead of STAPINPerf across
22 SPEC CPU2017 benchmark cases. STAPINPerf performs
one first-use source-semantic query per eligible routine.
Bars show mean slowdown relative to native execution
over five measured runs after one warmup.
Pin-only includes Pin JIT startup without Pintool
instrumentation. The case labeled \texttt{xz\_r} uses
the \texttt{657.xz\_s} executable with Rate train input.
Benchmarks are grouped by integer and floating-point
categories, not overhead rank.}
    \Description{Horizontal bar chart comparing Pin-only
and STAPINPerf slowdown relative to native execution
for 22 SPEC CPU2017 Rate benchmarks, grouped into
floating-point and integer workloads. The horizontal
axis is logarithmic. STAPINPerf has an overall
geometric-mean slowdown of 1.77 times native,
compared with 1.47 times for Pin-only. STAPINPerf
slowdowns vary substantially across workloads,
with several exceeding twice native runtime.}
  \label{fig:stapinperf-overhead}
\end{figure}

Figure~\ref{fig:stapinperf-overhead} shows whole-program slowdown
relative to native execution. Across the 22 benchmarks, the geometric
mean slowdown is 1.47$\times$ for Pin-only and 1.77$\times$ for
STAPINPerf. STAPINPerf's incremental geometric
mean overhead over Pin-only is 1.21$\times$.
This whole-program overhead includes context transfer,
symbol enumeration, instrumentation removal, and trace
regeneration; it does not isolate symbol-resolution cost.
All individual STAPINPerf/native
slowdowns remain below 5$\times$, ranging from 1.06$\times$ for
\texttt{lbm\_r} to 4.69$\times$ for \texttt{gcc\_r}.

STAPINPerf's incremental overhead is within approximately
2\% of Pin-only for \texttt{mcf\_r}, \texttt{leela\_r},
\texttt{exchange2\_r}, and \texttt{lbm\_r}, but reaches
2.27$\times$ for \texttt{roms\_r} and 1.98$\times$ for
\texttt{wrf\_r}. Pin-only/STAPINPerf mean times were
154.830/352.068~s and 91.850/181.920~s, respectively;
retained logs report 128 and 1,741 successful first-use
operations. We did not isolate the component costs
responsible for these outliers, and their causes remain
unresolved.

\subsection{Source-Query Cost Attribution}
\label{sec:eval-phase}
To characterize source-query latency, we instrument the
client and server paths of \texttt{get\_symbols()} and
measure client-observed round-trip time, excluding context
transfer and instrumentation lifecycle costs. Five runs
per benchmark use STAPINPerf's first-use mechanism,
yielding 45, 760, and 2,920 queries for
\texttt{bwaves\_r}, \texttt{xz\_r}, and \texttt{povray\_r},
respectively (9, 152, and 584 per run). These cases span
Fortran, C, and C++; they are not the three highest-overhead
cases. The five-run study used the frozen STAPIN evaluation
revision and Pin 4.0 (build 99633), but its execution host
could not be independently verified.

\begin{figure}[t]
  \centering
 \includegraphics[width=\columnwidth]
  {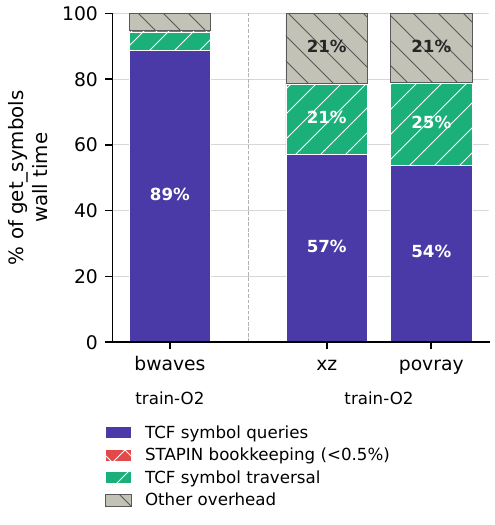}
  \Description{Stacked bar chart showing the percentage
breakdown of client-observed get_symbols query latency
for bwaves, xz, and povray. TCF per-symbol attribute
queries account for approximately 89, 57, and 54
percent, respectively. TCF traversal accounts for
approximately 6, 21, and 25 percent. STAPIN bookkeeping
contributes less than 0.5 percent in each benchmark.
Other overhead accounts for approximately 5, 21, and
21 percent.}
\caption{Decomposition of client-observed
\texttt{get\_symbols()} latency under STAPINPerf's
first-use instrumentation, pooled across five runs
per benchmark. TCF traversal and attribute queries
dominate; STAPIN bookkeeping contributes under
0.5\%. All three benchmarks use SPEC train inputs
and \texttt{-O2} builds.}
  \label{fig:getsymbols-phases}
\vspace{-12pt}
\end{figure}

For each query, monotonic-clock timestamps are collected on both sides
of the RPC and matched using the target process ID, thread ID, and a
per-thread query sequence number. We partition the complete
client-observed \texttt{get\_symbols()} latency into four categories:
TCF traversal outside the per-symbol callback; TCF attribute queries
performed for individual symbols; STAPIN bookkeeping around the
per-symbol results; and other overhead, including RPC transport,
dispatch, and event-loop overhead. Samples missing any required
client- or server-side phase are discarded rather than interpolated.
For each benchmark, elapsed times for all usable queries from all five
executions are pooled before computing the percentages in
Figure~\ref{fig:getsymbols-phases}. The pooled mean client-observed query latencies are
4.9 ms for \texttt{bwaves\_r}, 0.49 ms for
\texttt{xz\_r}, and 0.81 ms for \texttt{povray\_r}. Across five executions, sample coefficients
of variation of the summed query latency
were 0.166\%, 0.426\%, and 18.831\%,
respectively; all observations were retained.

Within the measured \texttt{get\_symbols()} round trip,
TCF traversal and per-symbol attribute queries dominate
attributed latency. Attribute queries account for
88.7\%, 57.1\%, and 53.8\% for \texttt{bwaves\_r},
\texttt{xz\_r}, and \texttt{povray\_r}, respectively;
TCF traversal contributes 5.5\%, 21.3\%, and 24.9\%.
STAPIN bookkeeping contributes only 0.45\%, 0.43\%,
and 0.24\%. The residual shares (5.3\%, 21.2\%,
and 21.0\%) include RPC transport, dispatch, event-loop
overhead, and server-side logging within timed intervals.
These first-use measurements do not isolate whole-program
overhead or establish faster symbol resolution than GDB;
they do not characterize repeated hot-point queries,
\texttt{evaluate\_expression()} latency, or reduced-
and IP-only contexts.

\subsection{Case Study: Source-Aware Analysis of Optimized Code}
\label{sec:eval-optimization}

The preceding experiments characterize performance;
we next examine STAPIN's source-semantic interface
under optimized code. We use a Pintool to associate
Pin's machine-level observations with source entities
and their runtime locations, including cases where
optimization changes or removes variable locations.

We demonstrate this capability with a source-aware dynamic analysis of
two differently optimized versions of the same program. Using
\texttt{-O2} and \texttt{-O3} builds of SPEC CPU2017
\texttt{povray\_r}, we analyze
\texttt{pov::Check\_And\_Enqueue}. Our Pintool,
\textsc{ScopeLocDiag}, instruments instructions in the routine and uses
Pin to count their dynamic executions. At each instrumented point, it uses
STAPIN with the current execution context to discover visible source
variables and classify their runtime locations as register, memory,
stack value, optimized away, or unavailable when no runtime location can be recovered from the available debug information and execution state.
Combining these source-semantic classifications with Pin's dynamic execution counts
produces, for each variable, the execution-frequency-weighted
distribution in Table~\ref{tab:o2o3-locations}.

\begin{table}[t]
\caption{Runtime-location classifications for source
variables in \texttt{pov::Check\_And\_Enqueue} at
\texttt{-O2} and \texttt{-O3}. Percentages are weighted
by dynamic execution frequency at each variable's
visible static program counters.}
  \label{tab:o2o3-locations}
  \centering
  \small
  \setlength{\tabcolsep}{3pt}
  \begin{tabular}{llrrrrr}
    \toprule
    Var. & Opt. & Reg. & Mem. & Stack & Opt.-away & Unavail. \\
    \midrule
    Queue & O2 & 96.9 & -- & --  & --  & 3.1 \\
          & O3 & 95.8 & -- & --  & --  & 4.2 \\
    BBox  & O2 & 89.3 & -- & --  & --  & 10.7 \\
          & O3 & 80.6 & -- & --  & --  & 19.4 \\
    tmin  & O2 & 12.3 & -- & --  & --  & 87.7 \\
          & O3 & 5.7  & -- & --  & --  & 94.3 \\
    dmin  & O2 & 43.5 & -- & 2.6 & --  & 54.0 \\
          & O3 & 24.3 & -- & 6.1 & --  & 69.6 \\
    Depth & O2 & 24.6 & -- & --  & --  & 75.4 \\
          & O3 & 26.0 & -- & --  & --  & 74.0 \\
    tmp   & O2 & --   & -- & --  & 6.4 & 93.6 \\
          & O3 & --   & -- & --  & 3.9 & 96.1 \\
    \bottomrule
  \end{tabular}
\vspace{-12pt}
\end{table}
These distributions illustrate STAPIN's source-aware
runtime classifications. For example, Queue remains
predominantly register-resident at both optimization
levels, whereas BBox shifts from 89.3\% register
locations at \texttt{-O2} to 80.6\% at \texttt{-O3}.

We cross-checked selected program-point classifications
against GDB: five optimized variable-location cases
agreed, one aggregate was only partially recoverable,
and one scope-boundary check behaved as expected.
These checks do not establish general semantic-value
correctness across optimized execution.
This case study demonstrates the composition that STAPIN is designed
to provide: Pin supplies dynamic machine-level execution information,
while STAPIN supplies source-level semantics for those execution
contexts. The Pintool can therefore implement a source-aware dynamic
analysis without directly parsing or interpreting debug information.

\subsection{Multithreaded Association and Overhead}
\label{sec:eval-multithreaded}

The preceding experiments use single-threaded application execution.
STAPIN, however, associates source-semantic queries with the execution
context of the calling application thread. We therefore examine requesting-thread association
when multiple application threads issue source-semantic
queries during multithreaded execution, and measure
STAPIN's incremental overhead as thread count increases.

We use the ref workload of SPEC CPU2017 Speed
\texttt{657.xz\_s}, which uses OpenMP, at 1, 4, and 8 application
threads. Each configuration is assigned the corresponding number of
physical CPUs and is evaluated natively, under Pin-only, and with
STAPINPerf. We use one warmup followed by three measured repetitions
and report ratios of their mean execution times. Across the nine thread-count/configuration
combinations, sample coefficients of variation
rounded to at most 0.32\% in eight cases; the
remaining 8-thread STAPINPerf case had a
coefficient of variation of 1.72\%. Live thread
observations confirm genuine concurrent execution: the requested
application-thread counts are realized on distinct physical CPUs,
including all eight STAPINPerf application threads simultaneously
executing on the eight assigned CPUs. The observations establish interleaved activity from
multiple application threads, not concurrent processing
of source-semantic queries by the STAPIN backend. In the four- and eight-thread configurations,
non-main threads accounted for 32--38\% of the
first-use queries in each run.

To check requesting-thread association, STAPINPerf records
the application thread for each semantic query and
independently verifies the returned symbol identity.
Across 12 STAPINPerf executions, 24,984 thread-specific
checks produced zero mismatches or first-use query failures.
These checks found no requesting-thread association errors
in the evaluated executions; they do not establish
correctness of all returned source-semantic values.

\begin{table}[t]
\centering
\caption{Multithreaded SPEC CPU2017
\texttt{657.xz\_s} (\texttt{ref}) evaluation.
Ratios use mean execution times for native, Pin-only,
and STAPINPerf runs. Across all STAPINPerf executions,
24,984 requesting-thread symbol-identity checks
produced zero mismatches.}
\label{tab:xzs-mt}
\begin{tabular}{rccc}
\toprule
Threads & Pin/native & STAPIN/Pin & STAPIN/native \\
\midrule
1 & 1.222 & 1.119 & 1.368 \\
4 & 1.252 & 1.006 & 1.260 \\
8 & 1.344 & 1.006 & 1.353 \\
\bottomrule
\end{tabular}
\end{table}

Table~\ref{tab:xzs-mt} reports the performance results. STAPINPerf's end-to-end slowdown over native execution is 1.368×, 1.260×, and 1.353× at one, four, and eight threads, respectively. Its incremental factor over Pin-only decreases from 1.119× at one thread to 1.006× at both four and eight threads.

%% file: sections/5_pinsight.tex
PinSight is an MCP server for source-aware dynamic analysis built on
STAPIN. It exposes tools for program exploration, source-semantic
queries, and the construction and execution of task-specific Pintools.
An LLM coding assistant can use PinSight while investigating a
developer's question interactively, or an autonomous
software-development agent can invoke the same interface as part of
its own hypothesis-testing loop.

Unlike an interface limited to a fixed set of debugging operations,
PinSight can generate new analysis code for the task at hand. The
generated Pintool combines Pin instrumentation with STAPIN source
semantics and can maintain analysis-specific state, correlate
observations across program points, and aggregate high-frequency
events in-process before returning compact results through MCP.

\subsection{PinSight Design and Implementation}
\label{sec:pinsight-architecture}

\begin{figure}[t]
  \centering
  \includegraphics[width=\columnwidth]{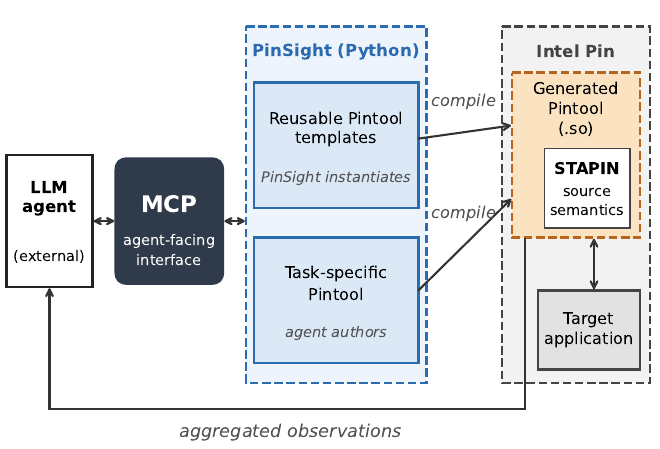}
  \caption{PinSight implementation and execution workflow. An external
LLM agent accesses PinSight through MCP and either invokes reusable
instrumentation templates or authors task-specific C++. Both paths
produce a STAPIN-enabled Pintool that executes and aggregates runtime
observations.}
\Description{PinSight architecture and execution workflow.
An external LLM agent communicates through an MCP
interface with the Python PinSight server. PinSight
either instantiates reusable Pintool templates or
accepts agent-authored task-specific Pintools. Both
paths compile to C++ instrumentation that runs with
Intel Pin and uses STAPIN for source-level semantics.
The instrumented application produces runtime events,
which are aggregated and returned to the agent.}
  \label{fig:pinsight-architecture}
  \vspace{-12pt}
\end{figure}
PinSight is a Python MCP server through which an external LLM agent
discovers source-level program entities and constructs and executes
dynamic analyses (Figure~\ref{fig:pinsight-architecture}). STAPIN
maps source-level entities to their runtime representation. For
anticipated analysis patterns, PinSight instantiates reusable C++
instrumentation templates; otherwise, the agent can generate, build,
and execute a complete task-specific C++ Pintool through the same
interface.

PinSight compiles the generated C++ and launches the target
under Pin. The Pintool uses STAPIN for source semantics
and performs task-specific instrumentation and in-process
aggregation. Compilation, runtime, or validation failures
are returned to the agent for revision; successful aggregation
returns compact results rather than individual events.

\subsection{Usage Scenarios and the GDB Baseline}
We consider two usage scenarios. In \emph{assistant-mediated
debugging}, a developer remains in the interaction loop; GDB already
provides rich source inspection, scripting, expression evaluation, and
Python extensibility, and backend latency may be masked by model and
human interaction. We therefore do not position PinSight as a
replacement for GDB for ordinary one-off debugging.

In an \emph{autonomous software-development workflow}, runtime
investigation can instead become a repeated hypothesis--test loop.
PinSight lets an agent move task-specific state, correlation, and
aggregation into compiled instrumentation and return compact results.
Our GDB baseline uses its Python interface with persistent,
automatically continuing breakpoint callbacks, avoiding the overhead
of an interactive command sequence.
Our comparison examines the use of compiled in-process
instrumentation for repeated or correlated observations,
rather than whether GDB can express these analyses.
The measured runtimes are subject to differing observation
policies and timing boundaries, as detailed below.

\subsection{PinSight Evaluation Methodology}
\label{sec:pinsight-eval-methodology}
We evaluate PinSight in two experiments.
\textbf{Experiment 1 (fixed analysis)} compares STAPIN
and direct-GDB analyses of the same source-level task
using task-specific observation and aggregation.
\textbf{Experiment 2 (fixed question)} gives independent
agents the same developer question. Fresh Claude Code
2.1.241 sessions use the \texttt{claude-sonnet-5} model
in isolated worktrees. PinSight and, where feasible,
GDB sessions receive identical questions, binaries,
and inputs, but no application source code or
implementation strategy. Reference answers and
acceptance criteria remain outside agent worktrees.

The \texttt{bt\_son} task requires an exact call count
and a constancy determination, independently verified
using STAPIN and GDB.
The \texttt{literal\_price}
task requires a call count; value summaries and samples
are checked against independently observed returns.

An initial \texttt{literal\_price} oracle incorrectly
interpreted a DWARF location gap as an unavailable return
value. We preserved the original oracle, corrected the
scoring rubric, and reran the evaluation.

For single-threaded POV-Ray, three aggregate counts
were checked exactly against repeated reference
executions. For multithreaded POV-Ray, scheduling
variation required predeclared intervals derived
from 20 reference runs, supplemented by a separate
per-thread correlation check. Reference material
was withheld from agent worktrees, and final answers
were frozen before separate scoring.
 Experiment 1 therefore measures execution of a known
analysis; Experiment 2 measures analysis construction.

GDB provides DWARF-derived semantics through a
programmable Python interface. Our direct-GDB analyses
use persistent Python breakpoint callbacks for execution
and task-specific in-GDB aggregation, avoiding an MCP
or LLM round trip per event.

Exhaustive GDB execution may be impractical for
high-frequency tasks. We therefore run a predeclared
bounded pilot, measure its observation rate, and
extrapolate using the independently known total event
count. We calibrated this procedure on eight cases:
two LULESH, four xz, and two SPEC workloads.
These are feasibility projections, not guaranteed
runtime bounds.

Across the eight calibration cases for which exhaustive
GDB execution was practical, the pilot overpredicted
measured runtime by factors of 1.04--4.34.
We use this
estimate only for the coarse feasibility decision. Where GDB is
practical we report measured runtime; where even the most optimistic
calibrated projection reaches or exceeds one day, we classify
the exhaustive GDB arm as infeasible and do not launch it.

\subsection{Experiment 1: Fixed-Analysis Comparison}
\label{sec:pinsight-fixed-analysis}
Experiment 1 compares task-specific Pin/STAPIN Pintools
with direct-GDB analyses. GDB uses persistent breakpoint
callbacks with automatic continuation; Pin/STAPIN performs
the corresponding aggregation in the instrumented process.
The comparison starts after each analysis strategy is
specified and excludes LLM reasoning or analysis generation.

We first evaluate three source-level observation tasks at two
workload scales.
Two use
\texttt{xz}: observing \texttt{son} at entry to \texttt{bt\_find\_func}  and the value
returned by \texttt{get\_literal\_price}. The third observes a
frequently executed output parameter at \texttt{lulesh\_volume\_exit}.
For each workload configuration, we first use the bounded GDB pilot
described in Section~\ref{sec:pinsight-eval-methodology}. 
The two workload scales are LULESH
\texttt{-s 10} and \texttt{-s 25},
and xz inputs of 256~KB across 7 files
and 12.55~MB across 1,063 files.

\begin{table}[t]
\centering
\caption{Execution times for fixed Pin/STAPIN and direct-GDB
analyses. Observation policies and timing boundaries differ;
raw times are not equivalent-analysis speedups. The POV-Ray
GDB runtime is projected rather than measured.}
\label{tab:gdb-comparison}
\small
\setlength{\tabcolsep}{2pt}
\begin{tabular}{lrrr}
\toprule
Task & Events & STAPIN & GDB \\
\midrule
\texttt{lulesh\_volume\_exit}
  & 462K & $\approx$1.0 s & 34.42 s \\
\texttt{xz\_bt\_son\_entry}
  & 149.6K & 1.55 s & 13.93 s \\
\texttt{xz\_literal\_price\_exit}
  & 205.9K & 1.55 s & 15.49 s \\
\texttt{lulesh\_volume\_exit}
  & 23.5M & 22.60 s & 1766.70 s \\
\texttt{xz\_bt\_son\_entry}
  & 7.78M & 6.76 s & 666.47 s \\
\texttt{xz\_literal\_price\_exit}
  & 9.94M & 7.01 s & 746.10 s \\
\texttt{povray\_bbox\_violation}
  & 54.7M & 144.9 s & multi-day$^{\dagger}$ \\
\bottomrule
\end{tabular}

\smallskip
{\footnotesize $^\dagger$GDB projection from 2,000 events; exhaustive run not performed.}
\vspace{-12pt}
\end{table}
The measured runtimes use different observation policies
and timing boundaries. Both fixed LULESH analyses count
every routine exit but evaluate only ten volume samples.
For \texttt{son}, Pin samples ten values while GDB evaluates
every invocation. The fixed \texttt{literal\_price} analysis
counts every exit but recovers no numeric price in its ten
samples. Thus, raw times illustrate different observation
and implementation strategies, not equivalent-analysis
speedups. For scalar tasks, Pin timings include compilation
and startup; GDB timings cover execution from
\texttt{continue} to exit. POV-Ray Pin timing excludes
compilation. These are single-run measurements without
variance estimates or matched no-task baselines.

The larger POV-Ray analysis in
Section~\ref{sec:pinsight-live-agent} correlates state
across two routines over approximately 54.7 million
dynamic events. A 2,000-event direct-GDB pilot sustained
about 38 events/s, projecting an exhaustive run of
multiple days. Even dividing this projection by the
largest overprediction factor in our eight-case calibration
(4.34$\times$) leaves approximately 3.9 days.
Under our predeclared feasibility rule, we therefore
did not launch exhaustive GDB analysis. Pin/STAPIN
completed the corresponding analysis in approximately
145 seconds. We report GDB as \emph{infeasible} under
the experimental budget, not as a measured slowdown.

Both Pin/STAPIN and GDB's Python interface can express
these source-aware observations. The evaluated strategies
exhibit different costs and feasibility under differing
observation policies and timing boundaries.
Experiment~2 asks whether an LLM agent can construct
the required analysis from a developer question.

\subsection{Experiment 2: Live-Agent Analysis}
\label{sec:pinsight-live-agent}

Experiment 2 evaluates agent construction of runtime analyses
from developer questions. We study three tasks across four conditions:
two xz tasks and single- and multithreaded POV-Ray.
A representative frozen question asks:
\begin{quote}
\small
Does \texttt{pov::Check\_And\_Enqueue} ever enqueue a node whose
bounding box does not overlap the ray? Report the total number of
calls, enqueues, and such violations.
\end{quote}

The task requires correlating ray and bounding-box state
across calls, determining whether an enqueue occurs, and
testing the geometric relationship before aggregating
results. Without application source access, PinSight lets
the agent synthesize a task-specific Pintool using STAPIN's
source-level semantics.

As described in Section~\ref{sec:pinsight-eval-methodology}, fresh sessions ran in isolated worktrees
without access to the private reference answers, and answers were frozen
before scoring.

Table~\ref{tab:pinsight-live-agent} summarizes the results.
PinSight produced executable Pintools and correct final
answers in all four evaluated conditions; this is not
a first-attempt success rate.
Independent GDB agents solved both
\texttt{xz} tasks. GDB was faster on both: 56 versus 397~s
for \texttt{bt\_son}, and 96 versus 140~s for
\texttt{literal\_price}.

For POV-Ray, our separate GDB feasibility pilot projected
multiple days of execution; no live GDB agent was launched.
Unlike fixed analysis, the live-agent \texttt{son} task
evaluated all 149,588 routine entries. GDB independently
confirmed the count and within-run pointer constancy.
For each entry, the Pintool called
\texttt{set\_context()} with a full context.
It then invoked STAPIN's
\texttt{evaluate\_expression()}.

\begin{table}[t]
\centering
\caption{Live-agent evaluation. Time is end-to-end agent-session
wall-clock time to the submitted answer. A dash indicates that no
live GDB arm was run because the bounded pilot projected the
exhaustive analysis to require multiple days.}
\label{tab:pinsight-live-agent}
\small
\setlength{\tabcolsep}{3pt}
\begin{tabular}{llccrr}
\toprule
App. & Task & PinSight & GDB
     & \multicolumn{1}{c}{PinSight}
     & \multicolumn{1}{c}{GDB} \\
     &      &          &
     & \multicolumn{1}{c}{Time (s)}
     & \multicolumn{1}{c}{Time (s)} \\
\midrule
POV-Ray & bbox, 1T       & correct & --                & --  & -- \\
POV-Ray & bbox, MT       & correct & --                & 977 & -- \\
xz      & bt\_son        & correct & correct           & 397 & 56 \\
xz      & literal\_price & correct & correct$^\dagger$ & 140 & 96 \\
\bottomrule
\end{tabular}
\smallskip
{\footnotesize $^\dagger$First GDB session gave no answer; independent second session succeeded.}
\vspace{-14pt}
\end{table}

The xz comparisons reinforce that PinSight is not a replacement for
GDB: successful GDB agents required only 37 and 33 lines of analysis
code versus 126 and 82 for PinSight. For
\texttt{xz\_literal\_price\_exit}, the first GDB session attempted
per-invocation return tracking and did not complete; an independent
second agent instead identified a single static return point and
answered correctly with one automatically continuing breakpoint.
Thus an agent can discover an efficient GDB formulation when one
exists.
The live-agent xz investigations differ in implementation
and observation policy from the similarly named fixed
analyses in Table~\ref{tab:gdb-comparison}.

For the much higher-frequency POV-Ray task, our
feasibility screen led to a different outcome.
A 2,000-event GDB pilot sustained approximately
93 observations/s in the Experiment~2 environment.
Extrapolation to approximately 54.8 million events
gives 6.83--6.84 days. Dividing by the largest observed
calibration overprediction factor (4.34$\times$)
leaves approximately 1.57 days, still above our
predeclared one-day feasibility threshold.
This sensitivity estimate is not a guaranteed lower
bound. Neither exhaustive POV-Ray GDB arm was
launched; both were excluded before an agent was
asked to solve the task.

These results illustrate two regimes: GDB is an effective substrate for
modest one-off investigations, while PinSight enables high-frequency,
task-specific observations to execute and aggregate as compiled
instrumentation. The latter is especially useful when runtime
investigation is repeated inside an autonomous hypothesis--test loop.

\subsection{Agent-Constructed Multithreaded Analysis}
\label{sec:pinsight-mt-agent}

The multithreaded POV-Ray task requires cross-routine
state correlation, unlike the single-point observations
in the \texttt{xz} tasks. The analysis must associate
state observed while processing a candidate node with
the later decision to enqueue that same candidate,
despite concurrent application threads.

Given the frozen developer question and access to the target binary
and PinSight interface, the agent identified the relevant program
points and constructed a Pintool that maintains per-thread analysis
state across them.
In doing so, it
discovered that the enqueue path reaches the insertion routine through
a tail \texttt{jmp}, rather than the conventional call/return structure
initially assumed by the generated analysis, and repaired its
instrumentation accordingly. The final synthesized implementation used
C++ \texttt{thread\_local} state to associate observations belonging to
each application thread and performed the bounding-box/ray test inside
the instrumented process. Using debug-visible type and field information to recover the runtime layout, the agent independently generated a standard ray--AABB slab test from its general algorithmic knowledge; neither application source nor our reference implementation was available to it. 
In the live-agent \texttt{literal\_price} and POV-Ray
investigations, STAPIN supported source-semantic discovery,
while generated Pintools used native Pin register or memory
reads and in-process aggregation rather than per-event
STAPIN queries.

The final analysis reported 54,767,668 calls, 33,901,000 enqueues, and
8,180 violations, all within the independently characterized
acceptance intervals. Because matching aggregate counts alone do not
establish correct multithreaded state association, we separately
validated the generated state mechanism using an independent
supervisor-side Pintool at the same two correlation points. Across
33,895,828 correlation events from six observed threads, the verifier
reported zero thread-token mismatches, zero observations without a
corresponding entry, and zero unpaired entries. These checks validate the recorded thread-state
associations at the instrumented correlation points;
they do not independently establish the correctness
of every geometric predicate or aggregate count.

This complements the multithreaded STAPIN validation in Section~\ref{sec:eval-multithreaded}: here, the agent constructs an end-to-end analysis whose task-specific state must remain correctly associated across concurrent execution. The per-thread storage is supplied by Pin and C++, while STAPIN provides the source-semantic discovery used to construct the analysis.

\paragraph{Use of generative AI}
STAPIN itself was designed and implemented without
generative AI. Generative AI assisted PinSight development,
debugging, experimental workflows, and manuscript
preparation. LLM agents are also explicit participants
in the PinSight evaluation. The authors reviewed the
generated analyses, experimental results, and manuscript,
with independent checks where described, and take
responsibility for the final content.

%% file: sections/6_related_work.tex
SystemTap~\cite{Prasad2005SystemTap} integrates dynamic
instrumentation with DWARF-derived source-level probe points and
access to target variables, demonstrating that source-aware dynamic
instrumentation is not itself new. DynamoRIO's
DrSyms~\cite{DynamoRIO2017DrSyms} and DynInst's
SymtabAPI~\cite{DynInstSymtabAPI} similarly provide reusable
symbol, source-line, and type information. STAPIN's contribution is the integration of
TCF-derived source semantics with Pin's live
execution contexts and instrumentation callbacks. 

PinADX~\cite{lueck2012pinadx} integrates Pin with interactive
debugging, allowing GDB to inspect applications executing under Pin
and Pintools to extend the debugger with instrumentation-based
operations. Unlike PinADX's debugger-assisted approach, STAPIN
integrates source-level semantics into a Pintool
runtime API without requiring stop-and-inspect
debugger interaction. We have not experimentally
compared the two systems.

Recent systems expose runtime state to LLMs in different ways.
ChatDBG~\cite{levin2024chatdbg} gives an LLM access to conventional
debuggers for root-cause analysis; LDB~\cite{zhong2024ldb} uses
basic-block-level intermediate state for stepwise verification; and
ADI~\cite{xiang2026adi} provides an agent-oriented dynamic-analysis
interface that reduces low-level debugger interaction. PinSight
explores a complementary model: using STAPIN, an agent constructs
task-specific Pintools whose instrumentation and aggregation collect
the runtime observations required by a source-level question.

Schiff~\cite{schiff2026} investigates LLM-generated
Intel Pin instrumentation through an MCP interface.
That work emphasizes agent generation and execution
of instrumentation tools, whereas PinSight uses STAPIN
to expose live source-level semantics for discovery
and task-specific runtime analysis.

%% file: sections/7_conclusion.tex
This work shows that source-level program semantics can
be exposed as a programmable runtime abstraction for
dynamic binary instrumentation. STAPIN provides Pintools
with source locations, variables, types, runtime locations,
and expressions while retaining Pin's control over
instrumentation. 
Evaluation across 22 SPEC CPU2017 benchmark
cases with Rate train inputs demonstrates
practical incremental overhead and
characterizes source-query latency.
Optimized-code
and multithreaded experiments demonstrate bounded
source-aware analysis and requesting-thread association.

PinSight demonstrates how this abstraction supports
agent-driven runtime analysis. Through an MCP interface,
LLM agents construct task-specific Pintools whose
instrumentation and aggregation execute in-process.
PinSight produced correct final answers in all four
evaluated live-agent conditions, including a multithreaded
cross-routine investigation. An independent supervisor-side
check found zero thread-state association mismatches
across 33,895,828 correlation events at the instrumented
points. Together, these results show how source-level
runtime semantics can support conventional dynamic
analysis and agent-constructed analyses over optimized
binaries.

%% file: sections/8_appendix.tex
\begingroup
\emergencystretch=3em
\lstset{aboveskip=3pt,belowskip=3pt,lineskip=0pt}
\setlength{\parskip}{0pt}
\subsection{Overview and Availability}

The research system described in Sections 1--7 combines
Intel Pin, STAPIN source-level semantic services, and
PinSight's agent-directed instrumentation interface.
The Linux x86-64 distribution has two independently
usable components:

\begin{itemize}
\item A binary-only STAPIN evaluation with six precompiled
Pintools, the runtime plugin, \texttt{ExpressionEval.json},
public workloads, and validators. It reproduces four
selected demonstrations and includes neither STAPIN
headers nor a standalone STAPIN client library.

\item PinSight Core, an interactive edition using standard
Intel Pin without STAPIN. It supports native binary
discovery and task-specific Pintool synthesis through
MCP, but does not provide STAPIN source-level symbol
or expression services.
\end{itemize}

Both components use Intel Pin 4.3 (build 99850) and
separate Docker environments. Core illustrates the
applicability of agent-directed instrumentation beyond
STAPIN but does not reproduce the full semantic agent
investigations described in this paper. The current public
edition does not support interactive STAPIN-enabled
investigations. Future integration is intended subject to
STAPIN availability and applicable licensing permissions.
PinSight is not an LLM: a separately installed,
authenticated coding agent selects operations, authors
instrumentation, and interprets observations.

Upon coordinated release, the companion repository at
\url{https://github.com/hgpatil/PinSight}
will provide integration instructions and tutorials,
and the versioned research artifact (version~1.0.0-core)
will be available on Zenodo at
\url{https://doi.org/10.5281/zenodo.24290975}.
The PinSight Core executable is distributed in binary
form, not as implementation source.

\subsection{Execution Environment and Artifact Integrity}

The two environments target Linux x86-64 and use Docker
with separate image identities. The archive checksum and
internal file manifest establish the identity of the distributed
inputs. Builds obtain dependencies from network-accessible
package repositories and are not hermetic. Runtime containers
operate without network access. The companion repository
provides prerequisite checks, download, build and validation
instructions, following the artifact's \texttt{START\_HERE.md}.
Detached MCP subprocesses require noninteractive Docker
access; interactive terminal access alone is insufficient.
Docker authorization is an administrator decision and can
confer root-equivalent privileges.

\subsection{Deterministic STAPIN Demonstrations}

The precompiled evaluation isolates selected semantic
instrumentation capabilities from coding-agent behavior.
Its four demonstrations require no model credentials:
\begin{itemize}\setlength{\itemsep}{0pt}
\item \path{workload.lulesh}: observes source-level values
including argument count and rank, checks source routine
mapping, and compares scientific output with a native run.
\item \path{workload.xz}: examines runtime values including
match-length and cyclic-buffer parameters, checks routine
entry counts against a native Pin reference, and validates
compressed output by reconstructing the original input.
\item \path{workload.povray.wt1}: examines semantic observations
in single-worker rendering and checks raster agreement with
reference executions.
\item \path{workload.povray.wt4.cplus}: examines bounded
multithreaded observations and requesting-worker association.
The validator distinguishes worker-level evidence from
cross-process thread identity and container-level cleanup.
\end{itemize}
All four workload validators passed after fresh extraction
and installation on each of two author-operated Linux x86-64
hosts. On the second host, formal WT4 container finalization
was not performed; its PASS is limited to the observer/process
assessment. These checks do not reproduce the full performance
evaluation in Sections~\ref{sec:evaluation} and~\ref{sec:pinsight}.

\subsection{Independent Core Environment and Installation Check}

The separate Core image provides native instrumentation
without STAPIN. Its deterministic installation check exercises
actual MCP initialization, session admission, native discovery,
dynamic compilation, Pin execution, structured completion,
application output checking, session termination and cleanup.
This establishes more than successful image construction or
MCP registration alone. The check passed on both author-operated
hosts without model credentials. User binaries must be compatible
with the execution environment.

\subsection{Connecting a Coding Agent to PinSight Core}

A host coding agent connects to Core through a local MCP
stdio launcher. The prepared connection binds the admitted
image, a read-only target mount and a writable output mount.
Generated C++ is compiled and the target executes inside
Docker. The companion deployment guide specifies directory
ownership, permissions, client registration and launch commands.
Successful registration alone does not establish initialization
or discovery of the available tools.

Core exposes \path{start_session}, \path{explore_binary}, \path{count_calls}, \path{count_instructions}, \path{capture_register}, \path{trace_memory}, \path{synthesize_tool}, and \path{end_session}. Native discovery identifies available binary routines, not source-level types or variable locations. Exploration and synthesis may execute the application repeatedly; use controlled inputs and consider side effects. Restricted container privileges, no network and bounded resources do not guarantee safe execution of adversarial code.

Three live Core investigations used Codex CLI 0.167.2 with isolated authenticated configuration, a read-only shell sandbox, on-request approvals and explicit preapproval of five MCP operations (session start/end, discovery, call counting and synthesis). Preapproval covers accepted arguments, including generated-code compilation and execution, rather than individual argument review. The backend model identity was not established. Four earlier deployment attempts failed before valid runtime evidence was obtained; after correcting directory permissions and qualifying the actual execution path, three fresh answer-separated investigations passed. This is functional qualification, not a strictly blinded or comparative model study.

\subsection{Tutorials: Packaged Applications}

The companion guides supply answer-free prompts and separate verification instructions for LULESH and xz. For LULESH, the agent is asked to rank main-image routines by dynamic entry frequency, coalescing aliases at the same runtime address. In the qualified run, Codex discovered routines and generated a native profiler. It reported 13,773 entries, of which the top ten accounted for 12,376 (89.857\%). This measures entry frequency, not elapsed-time hotness. Scientific output fields agreed with the native reference; timing and thread-count fields were excluded by the established validator.

A subsequent personal reproduction on a second author-operated
host used Codex CLI 0.172.0 with interactive and session-scoped
approvals. It discovered 70 distinct routine addresses, of which
57 had observed entries. The agent reported 15,705 entries and
14,144 in the top ten (90.0605\%); these aggregates were
recomputed from retained JSON and agreed with the answer.
The application reported 16 OpenMP threads, two iterations,
final origin energy $1.027369\times10^4$ and maximum relative
symmetry difference $5.457625\times10^{-15}$. Entry counts
need not agree across thread configurations. The aggregate
reconciliation does not independently establish the correctness
of every recorded count.

For xz, the question concerns the sixth incoming ABI argument of \texttt{bt\_find\_func}; this argument identity is supplied to the agent rather than discovered through source semantics. Codex generated native entry instrumentation and reported 155,234 entries with zero within-run pointer differences, agreeing with a fixed counter and the frozen reference. An initial result-schema incompatibility was corrected within the session. Compressed stdout matched the native reference byte for byte (34,496 bytes), and an integrity check passed. This is a within-run invariant for the packaged input, not a cross-run address comparison or the count for the different inputs in Section~\ref{sec:pinsight}.

\subsection{Tutorial: Bring Your Own Binary}

The supplied example uses a non-inlined routine \texttt{transform(const Item *, int)}. Compile a compatible Linux x86-64 binary and retain its native output and checksum. Supply the routine signature, System V x86-64 ABI and signed four-byte member at offset zero to the agent, but not the expected runtime values. Ask it to count entries, recover the member and factor at each entry, and determine whether the factor is constant.

In the qualified Core investigation, Codex discovered the routine and generated a native entry probe using \texttt{PIN\_SafeCopy}. It recovered four successful reads with values $[3,5,8,13]$ and factors $[7,7,7,7]$, with no failed reads. A fixed counter agreed after correcting a name lookup. Application stdout matched the native reference byte for byte. The signature and layout were supplied, not inferred by Core. The detailed tutorial provides the fixture, build commands and verification procedure.

\subsection{Interpreting Results and Retaining Evidence}
The host output directory retains per-connection evidence
under \texttt{connections/}. Identify the connection using
its launch receipt, target/image binding, and agent transcript.
Within \texttt{build/}, \texttt{pinsight\_gen/} holds generated
C++ and compiled Pintools, \texttt{results/} holds structured
results and completion markers, and
\texttt{application-output/} holds stdout/stderr.
Match files by invocation identifier and inspect the
generated code to establish what was measured.

A synthesized tool emits one newline-terminated JSON object
through \texttt{pinsight\_result\_stream}, separately from
application stdout. Check producer completion, result
freshness, capture completeness, timeout and overflow
indicators, and Pin process status. A zero Pin return code
does not independently establish application exit status.
Compare observations with a reference and application output
with an equivalent native run. Output equality does not prove
noninterference, nor does bounded sampling establish
population-wide properties. End the session, close the
connection, and verify container absence. In the original live LULESH investigation, the launcher
cleanup receipt was missing, but a separate host check
confirmed container absence. In the second-host investigation,
the receipt recorded SIGTERM and launcher exit code 143,
with container absence confirmed. The completed instrumentation
result and the launcher termination are distinct outcomes.
\subsection{Scope and Licensing}
The two-host reproduction was author-operated, not independent
third-party reproduction. The sealed artifact retains its original
one-host qualification statement; the subsequent evidence is
reported here. The validators establish specified functional properties,
not general correctness or comparative model quality.
Generated code and tool calls may vary; user binaries
require compatible dependencies and controlled inputs.
The artifact is mixed-license. Designated proprietary
Core components use the PinSight Research and Evaluation
License v1.0, permitting personal and academic research,
internal commercial research, evaluation, testing,
benchmarking, and nonproduction proofs of concept
without time limits. Production deployment and commercial
redistribution require separate authorization.
Other components retain their respective terms and notices;
no additional third-party rights are implied.
\endgroup